\documentclass[copyright,creativecommons]{eptcs}
\providecommand{\event}{ACL2 2025} 
\usepackage{breakurl}             
\usepackage{underscore}           
\usepackage{color}
\usepackage{fancyvrb}
\usepackage{float}
\usepackage{xspace}

\floatstyle{boxed}
\restylefloat{figure}

\newcommand{\hrefdoc}[2]{\href{https://acl2.org/doc/index.html?topic=#1}{\underline{#2}}}

\definecolor{darkcyan}{cmyk}{1.0,0.2,0.2,0.2}

\title{An Integration of Axiomatic Set Theory with ACL2}

\author{Matt Kaufmann
\institute{Department of Computer Science,
The University of Texas at Austin, Austin, TX, USA (retired)}
\email{kaufmann@cs.utexas.edu}
}
\def\authorrunning{M.~Kaufmann}

\def\titlerunning{ACL2(zfc)}

\begin{document}
\maketitle




ACL2(zfc) extends ACL2 with a formalization of set theory based on
{\em ZFC}, i.e., Zermelo-Fraenkel set theory (ZF) extended by the
Axiom of Choice (AC).  This extension is obtained with the {\em
  set-theory directory}, which is
\hrefdoc{ACL2\_\_\_\_COMMUNITY-BOOKS}{community books} directory
\href{https://github.com/acl2/acl2/tree/master/books/projects/set-theory}{\texttt{projects/set-theory/}},
by including the book \texttt{top.lisp} in that directory.  All
pathnames below are relative to the set theory directory, and the
current package for formulas displayed below is \texttt{"ZF"}.

Previous formal treatments of set theory include
Isabelle/ZF~\cite{Pau93,paulson-isabelle-zf}, which has been used to
develop considerably more set theory than has ACL2(zfc).  Our
contribution is to provide a proof assistant with the full power of
ACL2's reasoning automation for which ACL2's extensive libraries are
available, but with the expressive power of set theory, which supports
infinite sets and functions as first-class objects.  Our hope is that
ACL2-based verification efforts can take advantage of the extra
expressive power provided by ACL2(zfc) over that of ACL2.

This abstract gives only a brief overview of ACL2(zfc).  User-level
documentation may be found in topic \hrefdoc{ACL2\_\_\_\_ZFC}{ZFC} of
the ACL2+books manual~\cite{acl2-plus-books-manual}.  Foundational
issues are discussed in the topic
\hrefdoc{ACL2\_\_\_\_ZFC-MODEL}{ZFC-MODEL}, and worked out in detail
in file
\href{https://raw.githubusercontent.com/acl2/acl2/refs/heads/master/books/projects/set-theory/logic.txt}{\texttt{logic.txt}} in the set-theory directory.

As noted above, ACL2(zfc) can be viewed as extending ACL2 by including
\texttt{top.lisp}; we call this the {\em system view}.  But the
documentation topics above explain how ACL2(zfc) may also be viewed as
extending ZFC by {\em defining} all ACL2 primitives in set theory; we
call this the {\em logic view}.  In the logic view: \texttt{(cons x
  y)} is the classical ordered pair \verb|{{x},{x,y}}|, a natural
number $n$ is $\{0,1,\ldots,n-1\}$, and indeed every object is a set.
But the system view supports all of ACL2's capabilities, for example,
functional instantiation, without any \texttt{defaxiom} events or
trust tags.

These two views may appear to be contradictory: ZFC clearly proves the
consistency of ACL2, hence of the extension by including
\texttt{top.lisp} that produces ACL2(zfc), hence of the theory ZFC
supposedly contained in ACL2(zfc) --- so ZFC appears to prove the
consistency of ZFC, contradicting G\"{o}del's Incompleteness Theorem!
This paradox is resolved by a standard trick using what we call a {\em
  hypothesis function}: a constrained zero-ary function that is
locally witnessed by \texttt{nil} when introduced by
\texttt{encapsulate} but which returns \texttt{t} in the logic view.
The following example illustrates a key hypothesis function,
\texttt{zfc}, where the theorem says that the unordered pairs
$\{x,y\}$ and $\{y,x\}$ are the same.

{\small
\begin{verbatim}
(include-book "projects/set-theory/top" :dir :system)
(in-package "ZF")
(thm (implies (zfc)
              (equal (pair x y) (pair y x))))
\end{verbatim}
}

\noindent The formula above is thus a theorem of ACL2(zfc) in the
system view.  But in the logic view, hypothesis functions return
\texttt{t}, yielding the hypothesis-free theorem, \texttt{(equal (pair
  x y) (pair y x))}.

In everyday use of ACL2(zfc), one needn't think about the two views;
use of the system is really just taking the system view.  But if one
wants to think of the theorems as theorems of set theory, then one can
take the logic view and consider all hypothesis functions as returning
\texttt{t}.

\paragraph*{Axiomatization.}

Our axioms for ZFC are introduced in the book \texttt{base.lisp} (in
the set-theory directory), using an \texttt{encapsulate} event that
constrains functions according to the following signature.

\begin{Verbatim}[commandchars=\\\{\}, fontsize=\small]
(((zfc) => *)         {; {\em{discussed above}}}
 ((in * *) => *)      {; (in a x) \ensuremath{\Leftrightarrow \texttt{a} \in \texttt{x}}}
 ((pair * *) => *)    {; (pair x y) = \{x,y\}}
 ((min-in *) => *)    {; (min-in x) \ensuremath{\in} x {\rm\em (for {\tt x} \ensuremath{\neq \emptyset})} \ensuremath{\land} (min-in x) \ensuremath{\cap} x = \ensuremath{\emptyset}}
                      {;\ \ \ {\em[So min-in witnesses the ZF Axiom of Regularity, but}}
                      {;\ \ \ {\em\ does so uniformly, which gives us Global Choice.]}}
 ((union *) => *)     {; (union x) = \ensuremath{\bigcup\{\texttt{a}: \texttt{a} \ensuremath{\in} \texttt{x}\}}}
 ((omega) => *)       {; {\em{the set of natural numbers}}}
 ((powerset *) => *)) {; (powerset x) \ensuremath{= \{\texttt{y}: \texttt{y} \subseteq \texttt{x}\}}}
\end{Verbatim}

\noindent The local witness for \texttt{zfc} returns \texttt{nil} but
the other local witnesses are virtually irrelevant, because the
constraints typically have \texttt{(zfc)} as a hypothesis.  Consider
for example:

{\small
\begin{verbatim}
(defthmz in-pair
  (equal (in a (pair x y))
         (or (equal a x) (equal a y))))
\end{verbatim}
}

\noindent This \texttt{defthmz} macro call expands to a
\texttt{defthm} call by making an implication using hypothesis
function calls (just \texttt{(zfc)} by default), producing
\texttt{(implies (zfc) (equal ...))}.  This formula is trivially
provable in the first pass of the \texttt{encapsulate}, where
\texttt{(zfc)} is defined to be \texttt{nil}.

That \texttt{encapsulate} event introduces other definitions and
axioms.  We start here with two of them.  (The \texttt{defthmdz} macro is
similar to \texttt{defthmz} but disables the theorem.)

\begin{Verbatim}[commandchars=\\\{\}, fontsize=\small]
(defun-sk subset (x y) {; x \ensuremath{\subseteq} y}
  (forall a (implies (in a x) (in a y))))
(defthmdz extensionality {; {\em{Sets are determined by their elements.}}}
  (implies (and (subset x y) (subset y x))
           (equal (equal x y) t)))
\end{Verbatim}

\noindent As is well known, extensionality implies that every object is
a set.  (A non-set would presumably be distinct from the empty set
even though they have the same elements.)  We already noted above that
a natural number $n$ is $\{0,1,\ldots,n-1\}$ and ordered pairs are
sets; and axioms provide such support.

\begin{Verbatim}[commandchars=\\\{\}, fontsize=\small]
(defun singleton (x) ; \ensuremath{\{\texttt{x}\} = \{\texttt{x},\texttt{x}\}}
  (pair x x))
(defthm 0-is-emptyset ; \ensuremath{0 = \emptyset}
  (not (in a 0)))
(defthmdz n+1-as-union2 ; \ensuremath{\texttt{n}+1 = \texttt{n} \cup \texttt{\{n\}}}
  (implies (natp n)
           (equal (+ 1 n) (union2 n (singleton n)))))
(defthmdz cons-as-ordered-pair ; (cons x y) = \ensuremath{\{\{\texttt{x}\},\{\texttt{x},\texttt{y}\}\}}
  (equal (cons x y)
         (pair (singleton x) (pair x y))))
\end{Verbatim}

\noindent Other data types are also realized as sets; e.g.,
ACL2(zfc) can prove, assuming \texttt{(zfc)}, that $-3 =
\{0,1,(3~.~0)\}$.  See \texttt{base.lisp} for additional axioms, and
here is one more: a global version of AC, where \texttt{min-in} picks
an element of each non-empty set.  (Note that global AC is
conservative over AC~\cite{Felgner1971}.)

{\small
\begin{verbatim}
(defthmz min-in-1
  (equal (in (min-in z) z)
         (not (equal z 0))))
\end{verbatim}
}

But ZF also has two infinite axiom schemes: Comprehension, to form
subsets; and Replacement, to encompasses the range of a mapping from a
set.  ACL2(zfc) implements these with macros \texttt{zsub} and
\texttt{zfn}, respectively, such that each of their invocations
introduces a hypothesis function.  See documentation topic
\hrefdoc{ACL2\_\_\_\_ZFC}{ZFC} for details; here we give an example of
using \texttt{zsub}, taken from the book \texttt{restrict.lisp}, to define
the restriction of a relation to a set.  For a relation
\texttt{f} --- which, in set theory, is a set of ordered pairs --- and
a subset \texttt{s} of its domain, \texttt{(restrict f s)} is the set
of ordered pairs in \texttt{f} whose first component is in \texttt{s}.
Here is the \texttt{zsub} call introducing \texttt{restrict}, followed
by the key property that it generates.

\begin{Verbatim}[commandchars=\\\{\}, fontsize=\small]
(zsub restrict (f s) p f (in (car p) s)) ; (restrict f s) = \ensuremath{\{\texttt{p} \in \texttt{f}: \texttt{(car p)} \in \texttt{s}\}}
(defthm restrict$comprehension
  (implies (force (restrict$prop))
           (equal (in p (restrict f s))
                  (and (in p f) (in (car p) s)))))
\end{Verbatim}

\noindent Notice the hypothesis function call,
\texttt{(restrict\$prop)}.  As with most hypothesis function calls, it
is forced so that when it is missing from a theorem, a proof attempt
can run to a preliminary completion, followed by a forcing round
indicating clearly that we need to include that hypothesis.

We can now prove things about \texttt{restrict}, such as the
following.  Notice the \texttt{:props} argument, which is a list of
hypothesis functions for the theorem.  \texttt{:Props} defaults to
\texttt{(zfc)}, but here we also need the hypothesis
\texttt{(restrict\$prop)}, for application of
\texttt{restrict\$comprehension} during the proof.

\begin{Verbatim}[commandchars=\\\{\}, fontsize=\small]
(defthmz relation-p-restrict
  (implies (relation-p f) (relation-p (restrict f s)))
  :props (zfc restrict$prop) {\em{; Generate two corresponding hypotheses, as noted above.}}
  :hints (("Goal" :expand ((relation-p (restrict f s))))))
\end{Verbatim}

The use of \texttt{:props} with \texttt{defthmz} supports the two
views of ACL2(zfc): they generate hypothesis function calls for the
system view, but they are ignored for the logic view.  Each call of
\texttt{zsub} or \texttt{zfn} introduces a hypothesis function that is
stored in a special \hrefdoc{ACL2\_\_\_\_TABLE}{table}, one that is
consulted by \texttt{defthmz} to check that each symbol in the
\texttt{:props} is indeed a hypothesis function.

A related utility, \texttt{zify}, converts an ACL2 unary function
symbol to a ZF function (set of ordered pairs).  This example from
\texttt{zify.lisp} illustrates the use of \texttt{zify} and a
proof that uses computation.

\begin{Verbatim}[commandchars=\\\{\}, fontsize=\small]
(defun fib (n) ...) {\em{; Fibonacci function definition, as usual}}
(zify zfib fib :dom (omega) :ran (omega))    {\em{; {\tt{(zfib)}} = \ensuremath{\{\langle{x},y\rangle \in \omega\times\omega: y = {\tt{fib}}(x)\}}}}
(thmz (equal (map (zfib) '(0 1 2 3 4 5 6 7)) {\em{; Apply {\tt{zfib}} to each element of the list.}}
             '(0 1 1 2 3 5 8 13))
      :props (zify-prop zfib$prop))
\end{Verbatim}

\paragraph*{Library, Applications, and Future Work.}

The set-theory directory provides a substantial collection of rules
for reasoning about sets, including basic results like De Morgan's
laws.  Among the more interesting theorems proved are: Cantor's
Theorem that no function maps onto the powerset of its domain; a
set-theoretic statement of the Schr\"oder-Bernstein theorem using an
existing, purely ACL2 formulation~\cite{Jurgensen}; correctness of
transitive closure (in \texttt{tc.lisp}); and an
$\in$-induction principle (in \texttt{induction.lisp}).

Another application is the translation of higher-order logic into
ACL2(zfc)~\cite{hol-in-acl2}.  See the ACL2 community books directory
\href{https://github.com/acl2/acl2/tree/master/books/projects/hol-in-acl2/}{\texttt{projects/hol-in-acl2/}}.

Libraries for topology, abstract algebra, and the reals (as Dedekind
cuts) have been started in subdirectories \texttt{topology},
\texttt{algebra}, and \texttt{reals}, respectively.  The topology
library includes theorems about compactness that rely on finiteness
properties developed in subdirectory, \texttt{finite}.  These
illustrate how ACL2(zfc) can reason about infinite objects, which are
not represented in ACL2 alone.  Some topology proofs used Claude Code
(see comments), which seems to be very helpful for reasoning about
quantifiers in particular; it even figured out how to use a macro,
\texttt{defthme}, provided in the \texttt{utilities} subdirectory.

Some of the many opportunities for future work are listed in
documentation topic
\hrefdoc{ACL2\_\_\_\_ZFC-FUTURE-WORK}{zfc-future-work}.  One is to
increase proof automation.  Others are development of more pure
mathematics, including set theory and logic but also including further
development of analysis, topology, and algebra.  It would be
interesting to see an application to digital system verification (an
historic strength of ACL2) that takes advantage of the natural
representation in ACL2(zfc) of infinite objects including functions,
relations, and sets.  As has been the case with existing applications,
it is likely that future applications will push the development of
additional theorems in the set-theory library.

\paragraph*{Acknowledgments.}  We thank Konrad Slind for
the name ``ACL2(zfc)'' and for collaborating on our
translation~\cite{hol-in-acl2} from HOL4 to ACL2(zfc).  We also thank
the reviewers for helpful comments.

\bibliographystyle{eptcs}
\bibliography{set-theory}
\end{document}